\documentclass[11pt]{article}

\usepackage{graphicx}%
\usepackage{multirow}%
\usepackage{amsmath,amssymb,amsfonts}%
\usepackage{amsthm}%
\usepackage{mathrsfs}%
\usepackage[affil-it]{authblk}
\usepackage{caption}
\usepackage{titlesec}
\titlespacing*{\section}{0pt}{1.9ex plus 0.7ex minus 0.3ex}{1ex}
\titlespacing*{\subsection}{0pt}{1.9ex plus 0.7ex minus 0.3ex}{1ex}

\date{}
\title{Broadband, high-resolution digital Fourier-transform spectroscopy without the multiplex disadvantage}
\author[1]{Maarten R.A. Peters}
\author[2]{Wenchao Ma}
\author[1]{Diana Mojahed}
\author[3]{Joshua Chen}
\author[4]{Brian Neltner}
\author[1,5]{Samuel F. Serna Otalvaro}
\author[6,7]{Carlos A. R\'ios Ocampo}
\author[8]{Raphaël Pestourie}
\author[9]{Steven G. Johnson}
\author[1,10,*]{Juejun Hu}

\affil[1]{Department of Materials Science and Engineering, Massachusetts Institute of Technology, 77 Massachusetts Avenue, Cambridge, MA 02139, USA}
\affil[2]{Department of Chemistry, Massachusetts Institute of Technology, 77 Massachusetts Avenue, Cambridge, MA 02139, USA}
\affil[3]{Research Laboratory of Electronics, Massachusetts Institute of Technology, 77 Massachusetts Avenue, Cambridge, MA 02139, USA}
\affil[4]{Neltner Labs, Somerville, MA 02144, USA}
\affil[5]{Department of Physics, Bridgewater State University, 131 Summer Street, Bridgewater, MA 02324, USA}
\affil[6]{Department of Materials Science and Engineering, University of Maryland, College Park, MD 20742, USA}
\affil[7]{Institute for Research in Electronics and Applied Physics, University of Maryland, College Park, MD 20742, USA}
\affil[8]{School of Computational Science and Engineering, Georgia Institute of Technology, North Avenue, Atlanta, GA 30332, USA}
\affil[9]{Department of Mathematics, Massachusetts Institute of Technology, 77 Massachusetts Avenue, Cambridge, MA 02139, USA}
\affil[10]{Materials Research Laboratory, Massachusetts Institute of Technology, 77 Massachusetts Avenue, Cambridge, MA 02139, USA}
\affil[*]{Corresponding author: hujuejun@mit.edu}

\begin{document}
\maketitle
\begin{abstract} 
We demonstrate a packaged integrated digital Fourier-transform (dFT) spectrometer with on-chip photodetection that achieves 10~pm resolution over 1260-1640~nm (bandwidth-to-resolution ratio of 38,000). A first-difference regularization algorithm facilitates general-purpose spectrum reconstruction with a single regularization parameter, reducing computational overhead. For absorption spectra with dense narrow lines on a broad background, which challenge general-purpose reconstruction methods, a truncated Chebyshev background plus a sparse line component recovers acetylene line areas consistent with benchtop measurements, without prior knowledge of line positions or relative intensities. Operating the dFT simultaneously as a spectrometer and a reconfigurable notch filter suppresses a bright pump line while preserving reconstruction accuracy, mitigating the multiplex disadvantage in laser-pumped spectroscopy.
\end{abstract}

%%%%%%%%%%%%%%%%%%%%%%%%%%  body  %%%%%%%%%%%%%%%%%%%%%%%%%%
\section{Introduction}
Optical spectrum analysis enables a wide range of applications, including spectroscopic sensing, astronomical spectroscopy, optical network performance monitoring, hyperspectral imaging, and medical diagnosis \cite{yang2021miniaturization, peters2025integrated}. Traditional optical spectrum analyzers (OSAs) are relatively large, bench-top devices, consisting of bulky dispersive or movable elements. In recent years, there has been a significant research effort into low-cost, miniaturized spectrometers \cite{yang2021miniaturization} that enable emerging handheld or field-deployable spectroscopy applications. 

Various miniaturized spectrometers have been proposed, including miniaturized gratings \cite{kwa1992integrated}, grating-Fresnel lenses \cite{yang2010demonstration}, MEMS-actuated interferometers \cite{manzardo1999miniaturized}, 2D filter arrays \cite{wang2007concept, bao2015colloidal}, and metasurfaces \cite{faraji2018compact}. Photonic integrated circuits (PICs) offer an alternative route towards spectrometer miniaturization \cite{peters2025integrated}. PICs promise lithographic alignment of optical elements, long optical path lengths in spiral waveguides and resonators, and ready integration in so-called lab-on-chip devices in which the light source, sensing element, and detector are integrated onto a single chip \cite{singh2014midinfrared, lin2018midinfrared}.

Integrated photonic spectrometers include dispersive designs based on echelle or arrayed-waveguide gratings \cite{cheben2008echelle, song2010echelle, muneeb2013demonstration}, on-chip Fourier-transform (FT) spectrometers \cite{velasco2013high, li2014miniature}, and spectrometers employing computational reconstruction \cite{yang2021miniaturization, peters2025integrated}, such as speckle-based \cite{redding2013compact, redding2016evanescently, zhang2021compact, yi2022high, xu2023cavity, zhang2025scalable} and resonator-based designs \cite{cheng2021generalized, xu2023integrated, xu2023breaking, deng2026miniaturized, chen2026miniaturized}. Across these architectures, attaining finer spectral resolution over a broader bandwidth increases the number of resolvable spectral channels and generally necessitates longer optical paths or a larger number of spatial channels. Given the limited chip area available in PICs, accommodating these paths or channels entails a trade-off between spectral performance and device footprint \cite{peters2025integrated}.

Spectrometers based on cascaded tunable optical elements offer a route to overcome the aforementioned trade-off \cite{kita2016chip, kita2018high, yi2020integrated, yao2023integrated, yao2024chip_metrology}. Cascading tunable elements generates an exponential scaling in the number of optical states and thus the performance metrics of the device \cite{kita2016chip}. Computational reconstruction enables noise suppression and resolution enhancement, allowing for compact spectrometers operating at a high resolution over a broad bandwidth \cite{kita2018high, peters2025integrated}. Among them, digital Fourier-transform (dFT) spectrometer presents a promising architecture where cascaded binary optical switches select combinations of discrete waveguide delays in a two-arm interferometer. dFT spectrometers have been demonstrated on silicon photonic platforms from the near- to the mid-infrared \cite{kita2016chip, kita2018high, Du2022OpticalSwitches, Pavanello2019Digital, Mojahed2024OCTDFT, Peters2026BroadbandDFT}. Related designs have also been investigated on silicon-on-insulator, germanium-on-silicon, and silicon nitride platforms \cite{Soref2018Digital, Wei2023MidInfrared, NavaBlanco2025Glucose, NavaBlanco2025SkinCancer}. By combining complementary interferometric responses with efficient optical power collection, dFT and its variants afford the best overall balance of reconstruction quality across the broadband and sparse spectra tested in a recent spectrometer topology study \cite{hu2026grammar}.

Spectroscopic sensing, however, poses two challenges for reconstruction-based spectrometers that are not captured in such benchmarks. First, while general-purpose algorithms such as elastic-$D_1$ \cite{yao2023integrated, tua2023imaging, cui2026cascaded} can recover smooth broadband spectra and sparse spectra with a few sharp lines \cite{kita2018high}, general-purpose reconstruction methods struggle to reproduce closely spaced absorption lines, peak heights, and integrated areas, compromising quantitative spectroscopy. These absorption spectra generally contain numerous narrow features superimposed on a broad background. Prior work \cite{li2021chip, yao2023integrated} represents the smooth and narrow-line components as two full-length spectral vectors and uses separate regularization terms for the two components. This formulation increases the size of the inverse problem and introduces an additional penalty weight for the smooth component that is selected empirically. To reduce the computational cost, the sparse component can be constrained to specific absorption lines: for instance, a strategy employing a precalibrated look-up table was recently proposed to aid high-resolution reconstruction of sharp absorption features \cite{deng2026miniaturized}. However, such an approach requires prior knowledge and is not applicable in the general case of an unknown analyte.

Second, while FT spectrometers and similar reconstruction-based spectrometers benefit from the multiplex advantage (also known as Fellgett's advantage) when detector noise dominates \cite{Fellgett1958, harwit2012hadamard}, these spectrometers have long been considered ill-suited to laser spectroscopy where photon noise from a strong pump or excitation line obscures weak spectroscopic signals (the multiplex disadvantage) \cite{voigtman1987multiplex}. This limitation affects a wide range of techniques, including spontaneous Raman, coherent anti-Stokes Raman, Brillouin spectroscopy, fluorescence, photoluminescence, and two-color pump-probe measurements. The conventional approach is to add notch filters before detection, which can be implemented on-chip using microring resonators or Mach-Zehnder interferometers (MZIs) \cite{li2017experimental,tyndall2018ultrabroadband}. In demanding measurements such as Raman spectroscopy, laser rejection often requires an optical density above 6 (more than 60~dB of extinction), typically entailing cascaded filters \cite{carriere2012raman}. Each added filter increases system complexity and signal loss and can introduce spurious reflections. 

Here, we demonstrate a fully integrated and packaged dFT spectrometer fabricated on AIM Photonics' active silicon-on-insulator (SOI) platform with on-chip germanium photodetector readout. The device achieves a spectral resolution of 10~pm over a bandwidth of 380~nm, corresponding to
$\sim$$38000$ resolvable spectral channels and substantially improving on prior dFT demonstrations in both resolution and bandwidth. %We also develop a $D_1$ regularization algorithm that facilitates general-purpose spectrum reconstruction with fewer regularization parameters and lower computational overhead. 
To address the challenge that broadband spectra with narrow absorption lines often pose for regularization algorithms in quantitative spectroscopy, we introduce a reconstruction method that represents the smooth background in a truncated Chebyshev polynomial basis and recovers the lines as a sparse component on the full wavelength grid. This method reduces the size of the inverse problem and neither introduces a penalty weight for the smooth background nor requires any prior knowledge of the line positions. Finally, we demonstrate a route to overcoming the multiplex disadvantage \cite{voigtman1987multiplex} by operating the dFT simultaneously as a spectrometer and a reconfigurable, high-extinction notch filter at any selected wavelength within its operating band. This unique feature effectively suppresses photon noise from a bright spectral component to keep that noise from obscuring weaker features, thereby alleviating a major drawback shared by a broad range of reconstruction-based spectrometers.

\section{Methods and design}
\begin{figure}[htbp]
\centering\includegraphics[width=\textwidth]{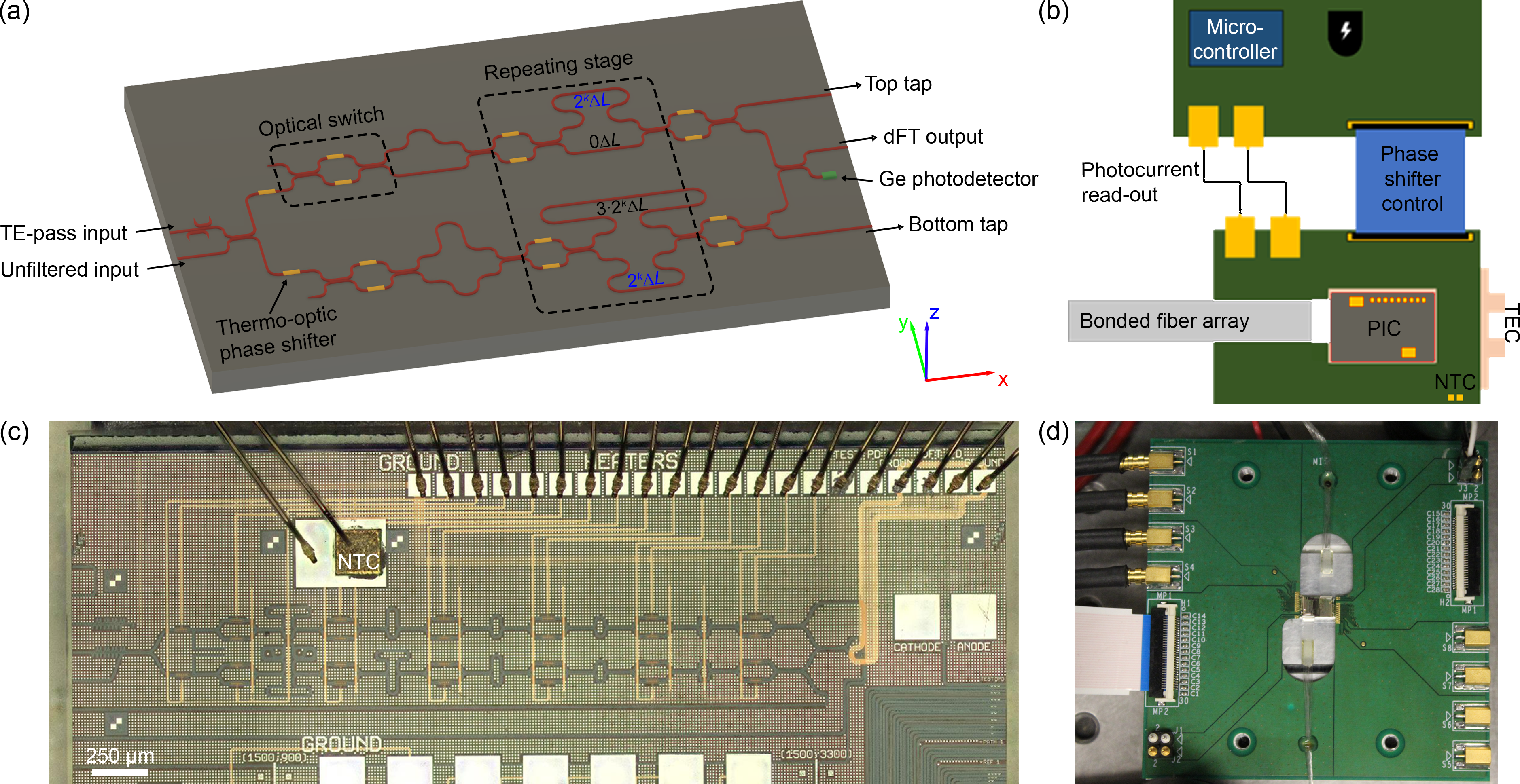}
\caption{(a) Schematic of the dFT optical circuit. (b) Schematic of the fully packaged dFT spectrometer device. (c) Optical micrograph of the wirebonded dFT chip. (d) Photograph of the optical package. \label{fig:fig1}}
\end{figure}

In the canonical dFT design~\cite{kita2016chip}, a tunable MZI uses cascaded thermo-optic (TO) switches in each arm to tune the optical path length difference (OPD) in discrete steps of $\Delta L$ (Fig.~\ref{fig:fig1}a). Each switch routes light along one of two paths, such that every switch permutation yields a distinct OPD. Our device adds two improvements: terminal-selecting switches after the final delay stage to reduce photon loss and analog TO phase shifters before the first switching stage to create additional states through direct tuning of the interarm phase. More importantly, these additions collectively enable on-demand control of the relative amplitude and phase of the two arms at any selected wavelength within the operating band, allowing the dFT spectrometer to also act as a reconfigurable optical filter. The analog phase shifters align a destructive-interference fringe in every switch state with the laser line to be filtered, whereas the terminal-selecting switches balance the arm amplitudes to achieve an exceptional filter extinction ratio. The dFT can thereby selectively suppress the strong line during spectral measurement, providing a route to overcoming the multiplex disadvantage.

The dFT chip is fabricated using AIM Photonics active SOI platform with a 220 nm thick silicon waveguide layer. The waveguide width is set to 340 nm for most of the device, to ensure single mode operation over a broad wavelength range (i.e. from 1260 to 1640 nm). The devices employs AIM Photonics process design kit (PDK) O-band TO phase shifters and the C+L-band digital Ge photodetector. We design a custom broadband 3dB-adiabatic coupler to enable the optical routing (see Supplemental Document Sec. S1). Light is coupled in and out of the chip through an non-linearly tapered edge coupler with a 180 nm tip width, chosen to balance mode size and substrate leakage. As the devices is designed for transverse-electric (TE) polarized light, TE-pass asymmetric directional couplers are integrated in one of the two input paths (see Supplemental Document Sec. S2). We integrate a total of five repeating switch stages, i.e. ten optical switches, using $\Delta L=1.5$ \textmu m, resulting in an on-chip device footprint of $\sim$1$\times$4 mm$^2$ including electrical routing (Fig. \ref{fig:fig1}c).

The dFT spectrometer chip is commercially packaged and interfaced with a custom read-out and control printed circuit board (PCB, Fig. \ref{fig:fig1}b). The full optical package (Fig. \ref{fig:fig1}d) includes Mitsubishi VH02 wire-bondable negative temperature coefficient (NTC) thermistors, a metal submount, a thermo-electric cooler (TEC) for thermal management.

The spectrometer operates by scanning through a set of pre-calibrated switching voltages containing a two appropriate voltage settings per optical switch, giving a total of 1024 unique switching states. The analog phase shifters at the start of each MZI arm (Fig. \ref{fig:fig1}a) can be employed to generate additional unique optical states by arbitrary tuning of the OPD in between the discrete steps. Before an unknown input spectrum ($\mathbf{s}$) can be reconstructed, the device is calibrated by measuring the transmittance to the on-chip PD at each wavelength of interest at each optical state using tunable lasers to construct the so-called calibration matrix ($\mathbf{G}$). 

\begin{figure}[!ht]
\centering\includegraphics[width=\textwidth]{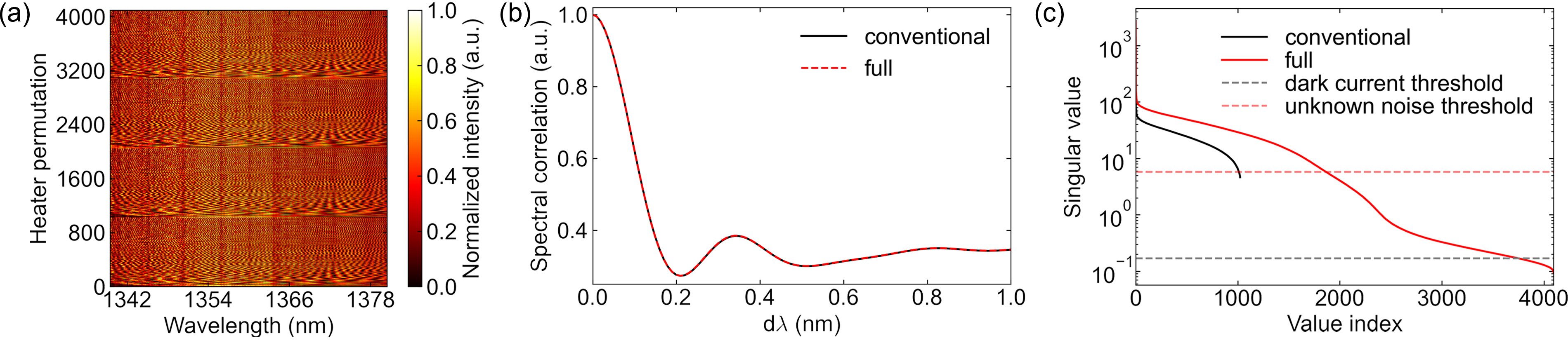}
\caption{(a) Color plot of the measured calibration matrix over a subset of the calibrated wavelengths. (b) Spectral correlation and (c) singular values, respectively, based on the conventional dFT calibration matrix ($\mathbf{G}_0$ with M=1024) compared to the full measured $\mathbf{G}$ (with M=4096). The horizontal dashed lines in (c) indicate denoising thresholds based on assumed dark current equivalent and unknown noise levels (black and red, respectively). \label{fig:fig2}}
\end{figure}

For most results presented in this work, $\mathbf{G}$ is calibrated over a wavelength range from 1260 nm to 1640 nm at four different voltages applied to the TO analog phase shifter in the bottom arm of the MZI, i.e., 0, 1.5, 3 and 4.5 V, at a wavelength step of 0.01 nm. This calibrated $\mathbf{G}$ thus comprises 4096 $\times$ 38001 elements (see exemplary subset of columns plotted in Fig.~\ref{fig:fig2}a). With $M=4096$ measurements at distinct optical states and $N=38001$ spectral channels, reconstruction of the input spectrum $\mathbf{s}\in\mathbb{R}^N$ from the measured interferogram $\mathbf{y}\in\mathbb{R}^M$ is underdetermined and requires regularization \cite{Hansen1998, peters2025integrated}.

%  In the elastic-$D_1$ formulation, the reconstructed spectrum $\mathbf{\hat s}\in\mathbb{R}^N$ is obtained by solving
% \begin{equation}\label{eq:elastic-D1}
%     \mathbf{\hat s} = \operatorname*{\arg\min}_{\mathbf{s}\succeq 0}\|\mathbf{G}\mathbf{s}-\mathbf{y}\|_2^2+\alpha_0\|\mathbf{s}\|_1+\alpha_1\|\mathbf{s}\|_2^2+\alpha_2\|\mathbf{D_1} \mathbf{s}\|_2^2,
% \end{equation}
% where $\mathbf{D_1}$ is the first-order difference matrix and $\alpha_0,\alpha_1,\alpha_2\geq 0$ are the coefficients for the $L_1$ \cite{Foucart2013,Hastie2015}, $L_2$ \cite{Kurokawa2011,Yang2012}, and $D_1$ penalties, respectively.

We develop a $D_1$ regularization algorithm that facilitates general-purpose spectrum reconstruction with fewer regularization parameters and lower computational overhead. Where the previously proposed elastic-$D_1$ regularization \cite{kita2018high} requires the use of three regularization parameters, i.e., for the $L_1$-norm and $L_2$-norm penalties on $\mathbf{s}$ and for the $L_2$-norm containing the first-order difference matrix (generally denoted as $\mathbf{D_1}$). We find that retaining only the $D_1$ term yields nearly the same reconstruction accuracy as elastic-$D_1$ for both sparse and continuous broadband spectra. Reducing the number of regularization coefficients from three to one substantially reduces the hyperparameter search space and the associated computational load. Examples of $D_1$-based reconstruction for both classes of spectra are presented in Sec.~\ref{sec:results}.

While (elastic-)$D_1$ yields accurate reconstructions of most continuous broadband spectra as well as sparse or narrow-line spectra, its first-order difference penalty hinders accurate reconstruction of spectra with many narrow absorption lines on a smooth broadband background. We therefore utilize a two-component formulation ($\mathbf{s}=\mathbf{s_1}+\mathbf{s_2}$) \cite{li2021chip, yao2023integrated}, which separates the spectrum into a the smooth background $\mathbf{s_1}$ and sparse narrow-line components $\mathbf{s_2}$. We reduce the size of the inverse problem by expressing $\mathbf{s_1}$ in a truncated Chebyshev polynomial basis \cite{Trefethen2019, ma2026inverse}:
\begin{equation}\label{eq:Chebyshev_basis}
    \mathbf{s_1}=\mathbf{C}\mathbf{x_1}, %\quad \mathrm{such~that} \quad \mathbf{s}=\bigg(
    %\mathbf{C} \quad \mathbf{I}
    %\bigg)\mathbf{x},
\end{equation}
with $\mathbf{x_1}$ representing the vector with Chebyshev expansion coefficients and $\mathbf{C}$ the Chebyshev-Vandermonde matrix. Since the Chebyshev polynomial basis is well conditioned on $[-1,1]$ \cite{Trefethen2019}, the spectrometer's bandwidth is first mapped onto this interval, such that each element $C_{jk}=T_k(\tilde\lambda_j)$, where $T_k$ is the $k$-th degree Chebyshev polynomial and $\tilde\lambda_j$ the mapped wavelength. Here $k=0,1,\dots,n$, with $n$ denoting the highest polynomial degree employed to express $\mathbf{s_1}$. We retain the full wavelength grid for $\mathbf{s_2}$, so the line positions need not be known in advance and apply an $L_1$ penalty to this narrow-line component only:
\begin{equation}\label{eq:least-squares-Cheb}
    \mathbf{\hat x} = \operatorname*{\arg\min}_{\mathbf{s}\succeq 0}\|\mathbf{Ax}-\mathbf{y}\|_2^2+\gamma\|\mathbf{s_2}\|_1, \quad \mathrm{where} \quad \mathbf{x} = \left(\begin{matrix}
        \mathbf{x_1} \\ \mathbf{s_2}
    \end{matrix}\right) \quad \mathrm{and} \quad \mathbf{A} = \mathbf{G}~\bigg(
    \mathbf{C} \quad \mathbf{I}
    \bigg),
\end{equation} 
where $\mathbf{I}$ is the ${N\times N}$ identity matrix. Consequently, $\mathbf{x}$ has length $N+n+1$ and $\mathbf{C}$ has dimensionality $N\times (n+1)$. The joint inverse problem remains underdetermined, but truncation to degree $n$ restricts the background to a smooth subspace without a separate penalty weight. The degree $n$ can be selected a priori based on the shortest period of variation expected in the background spectrum \cite{Trefethen2019}. Further constraining the sign of $\mathbf{s_2}$ renders the $L_1$-norm linear and simplifies implementation in quadratic program solvers \cite{Boyd2004}. In the case of direct absorption spectroscopy, for example, $\mathbf{s_2}$ can be constrained to be non-positive ($\mathbf{s_2}\preceq0$), giving $\|\mathbf{s_2}\|_1=-\mathbf{1}^\top\mathbf{s_2}$. 

\section{Results}\label{sec:results}
Before we discuss the experimental results, we analyze the correlation between the dFT spectrometer's transmittance at different wavelengths ($\lambda$) as quantified through the averaged spectral correlation function \cite{redding2012using}:
\begin{equation}\label{eq:spectral_correlation}
    C(d\lambda) = \left\langle\frac{\Bigl\langle G_i(\lambda_j)G_i(\lambda_j+d\lambda)\Bigr\rangle_j}{\Bigl\langle G_i(\lambda_j)\Bigr\rangle_j\Bigl\langle G_i(\lambda_j+d\lambda)\Bigr\rangle_j}-1\right\rangle_i,
\end{equation}
where $i$ indexes the optical states or measurements, $j$ indexes the wavelength points ($\lambda_j$). The elements in $\mathbf{G}$ are then denoted as $G_{ij}=G_i(\lambda_j)$, while $\langle\dots\rangle_j$ indicates averaging over all measured wavelength points ($\lambda_j$) and $\langle\dots\rangle_i$ denotes averaging over all optical states of the MZI. Note that $C$ is only defined wavelength difference ($d\lambda$) that are an integer multiple of the wavelength step used during calibration. 

We compare $C(d\lambda)$ for the full measured $\mathbf{G}$ (Fig.~\ref{fig:fig2}a) with the $C(d\lambda)$ when averaged over the first 1024 measurements only, i.e., considering the matrix $\mathbf{G_0}$ of size $1024\times38001$ that is constructed without any additional TO phase shifts. The calculated spectral correlation curves are nearly identical (Fig. \ref{fig:fig2}b), with a half-width at half-maximum of 0.1 nm. We conclude that the additional TO phase shifting does not significantly influence the spectral correlation and thus the resolution of the device. This can be explained from the fact that the spectral correlation and therefore the resolution is dictated by the maximum OPD between the two MZI arms, which is equal to $(1024-1)\Delta L$. The maximum OPD is thus not significantly impacted by the additional thermo-optically induced analog OPD that is on the order of one wavelength (see Supplemental Document Sec. S3).

Additionally, we calculate the singular values \cite{jackson2005user} based on the full $\mathbf{G}$ and compare with the singular values calculated from $\mathbf{G_0}$ (Fig. \ref{fig:fig2}c). We then compare these extracted singular values are compared to the threshold for denoising based on singular value decomposition (SVD)\cite{gavish2014optimal} for an unknown noise level (calculated based on full $\mathbf{G}$ with $M=4096$) and for a white noise level equivalent to the dark current of the PD. We conclude that the additional TO phase shift enables extraction of additional relevant spectral information from the fact that the singular values above an index of 1024 remain significant. We note that that the assumption of an unknown noise bases the denoising threshold on the median singular value and likely overestimates the noise level significantly.

\subsection{Performance validation using sparse and broadband spectra}
\begin{figure}[!ht]
\centering\includegraphics[width=\textwidth]{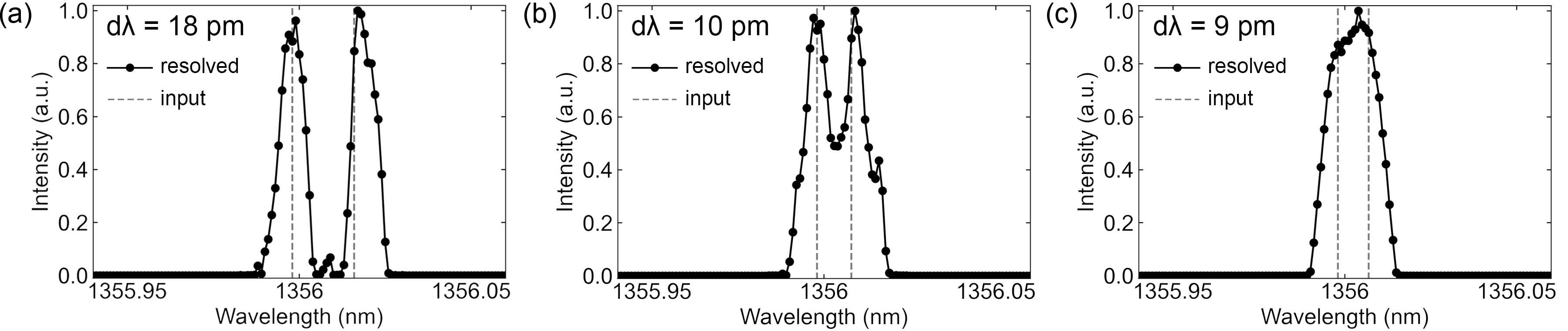}
\caption{(a-c) Reconstructed double laser line spectra with wavelength spacing ($d\lambda$) of (a) 18 pm, (b) 10 pm and (c) 9 pm. The vertical dashed lines represent the input laser wavelengths. \label{fig:fig3}}
\end{figure}

After calibration is performed, the spectrometer can be employed to resolve unknown input spectra. We start by determining the resolution of the device. We inject a spectrum consisting of the output of two tunable lasers into the dFT device and define the spectral resolution as the minimum spacing between the two laser lines that can be accurately resolved. For this resolution measurement, a smaller bandwidth but higher resolution calibration matrix is measured between 1355 and 1357 nm with a 0.001 nm wavelength step with OPD tuning in discrete steps only ($M=1024$), which as we discussed before does not impact resolution (Fig. \ref{fig:fig2}b). For wavelength separations of 0.01 nm and larger, the two tunable laser wavelengths are accurately resolved with $D_1$ regularization reconstruction (Fig. \ref{fig:fig3}a-b). When the wavelength separation is reduced to values below 0.01 nm (Fig. \ref{fig:fig3}c), the resolved spectrum resembles a single broadened peak, instead of two distinct laser lines. The device's spectral resolution is thus determined to be 0.01 nm and the calibrated wavelength step is fixed to 0.01 nm for the remainder of this work.

\begin{figure}[!ht]
\centering\includegraphics[width=\textwidth]{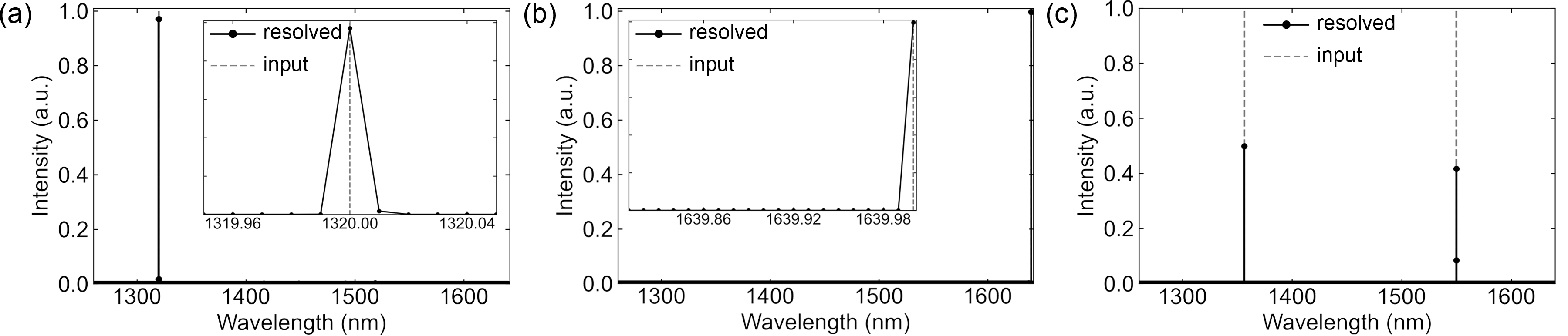}
\caption{(a-b) Reconstructed single laser lines at (a) 1320 nm and (b) 1640 nm. The insets show a zoom around the input laser wavelength. (c) Reconstructed double laser line spectrum with 193.8 nm wavelength spacing. \label{fig:fig4}}
\end{figure}

After the resolution has been determined, the spectral reconstruction is tested over the entire 380 nm bandwidth using the same tunable laser lines. We per perform measurements of single lines as well as widely spaced double line spectra. A spectrum comprising a single laser line is accurately resolved over the entire calibrated bandwidth, as demonstrate in Fig. \ref{fig:fig4}a-b for laser wavelengths of 1320 and 1640 nm. The double wavelength measurement is performed with a wavelength spacing of 193.8 nm, demonstrating that the dFT spectrometer also enables accurate reconstruction of a spectrum consisting of two widely spaced laser lines (Fig. \ref{fig:fig4}c).

Next, the broadband performance is evaluated using a calibrated $\mathbf{G}$ of 4096 $\times$ 38001 elements as mentioned above. Broadband spectra are generated using a multi-band superluminescent diode (SLD). We compare the reconstructed broadband spectra to a measurement of the same spectrum using a bench-top optical spectrum analyzer (OSA). The accuracy of the reconstructed spectrum is quantified using the coefficient of determination,  $R^2 = 1-\frac{\sum_{i=1}^{N}(\mathbf{s}-\mathbf{\hat s})^2}{\sum_{i=1}^{N}(\mathbf{s}-\overline{\mathbf{s}})^2}$ \cite{kita2018high}, with $\mathbf{s}$ being the input spectrum as measured by the OSA and $\overline{\mathbf{s}}$ the mean of $\mathbf{s}$.

\begin{figure}[!ht]
\centering\includegraphics[width=0.666\textwidth]{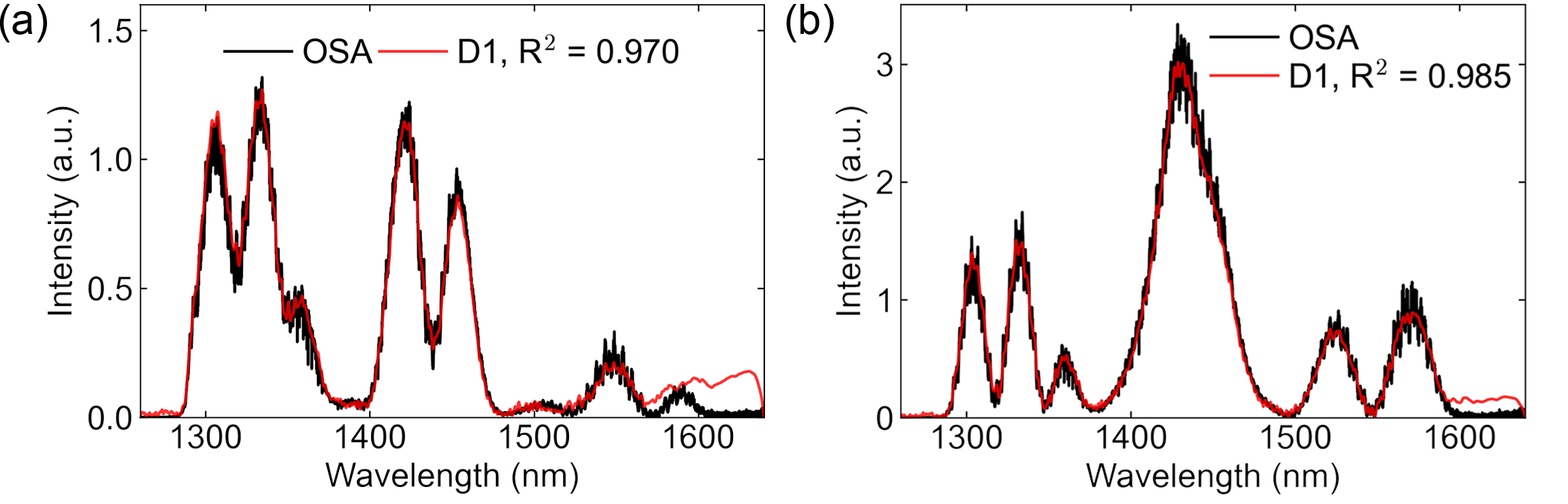}
\caption{(a-b) Reconstructed broadband spectra compared to reference measurement with a bench-top OSA. \label{fig:fig5}}
\end{figure}

The resolved broadband spectra (Fig. \ref{fig:fig5}) with $R^2$ values of 0.970 and 0.985 are in good agreement with the measured OSA spectrum, apart from the short period fluctuations observed in the OSA spectra that are attributed to Fabry-Perot (FP) interference from reflections in the set-up. Reconstruction of these high frequency FP signals is not only suppressed due to the $D_1$ regularization, but explicitly calibrated into $\mathbf{G}$. We notice a reduction in the reconstruction accuracy for wavelengths $>$1600 nm. The degraded performance at these longer wavelengths is attributed to the sharp decrease in photodetector responsivity at these wavelengths, resulting in a diminished SNR at longer wavelengths in the case of a broadband spectrum, while a narrowband signal (Fig. \ref{fig:fig4}b) is still accurately resolved.

\subsection{Spectral reconstruction for absorption spectroscopy}
\begin{figure}[!ht]
\centering\includegraphics[width=\textwidth]{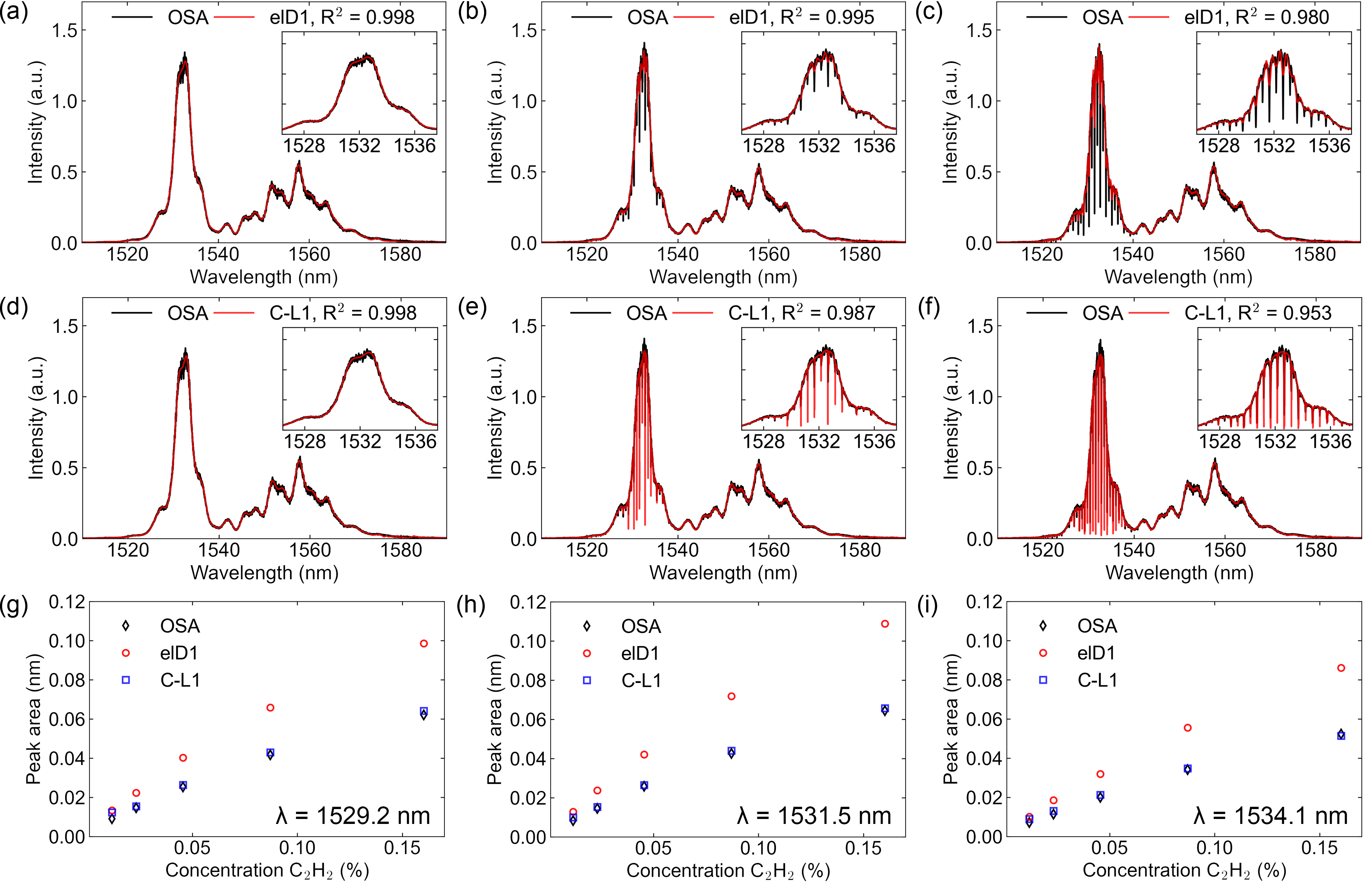}
\caption{(a-c) Absorption spectra reconstructed using elastic-$D_1$ (elD1) regularization compared to the absorption spectra as measured with a bench-top OSA for gas mixtures containing (a) 0 ppm, (b) 460 ppm, and (c) 1600 ppm acetylene. (d-f) Absorption spectra reconstructed in a Chebyshev polynomial basis with $L_1$ regularization (C-L1) compared to the absorption spectra as measured with a bench-top OSA for gas mixtures containing (d) 0 ppm, (e) 460 ppm, and (f) 1600 ppm acetylene. (g-i) Comparison of the area under the absorption peaks at wavelengths of (g) 1529.2 nm, (h) 1531.5 nm, and (i) 1534.1 nm as measured with a bench-top OSA, with the dFT spectrometer using elastic-$D_1$ regularization, and by reconstructing in a Chebyshev polynomial basis with $L_1$ regularization. \label{fig:fig6}}
\end{figure}

We compare the reconstruction accuracy of the Chebyshev two-component
formulation (Eq.~\ref{eq:least-squares-Cheb}) with that of elastic-$D_1$ on
gas absorption spectra. The multi-band SLD cascaded with an erbium-doped fiber amplifier (EDFA) serves as a broadband light source. Given the limited bandwidth of the EDFA gain spectrum, we restrict reconstruction to 1480--1640~nm. Acetylene absorption spectra are generated by passing the broadband spectrum through a Herriott cell filled with gas mixtures of varying C$_2$H$_2$ concentrations. Reference spectra are recorded with the bench-top OSA (with a resolution of 0.02~nm). The highest polynomial order in the Chebyshev basis is fixed at $n=600$,

In the case of a Herriot cell filled with pure Ar gas (0 ppm C$_2$H$_2$, Fig.~\ref{fig:fig6}a and Fig.~\ref{fig:fig6}d), we recover the background spectrum with high accuracy for either method ($R^2=0.998$). In the case of gas mixtures containing C$_2$H$_2$ (Fig.~\ref{fig:fig6}b-c and Fig.~\ref{fig:fig6}e-f), recovered $R^2$ values decrease slightly but remain high (0.995 and 0.980, respectively, for elastic-$D_1$ and 0.987 and 0.953, respectively, for the two component method). Despite the slightly higher $R^2$ in the case of elastic-$D_1$ regularization, the reconstructed spectra do not accurately reflect the sharp absorption features in the transmitted spectrum (insets in Fig. \ref{fig:fig6}). The choice of regularization parameters that yields the most accurate reconstruction of the background spectrum is dominated by the $D_1$ regularization. The regularization algorithm thus favors a smooth solution, resulting in a broadening of the absorption features, even though the locations of the main absorption peaks in terms of wavelengths are accurately recovered.

The results show that the $R^2$ score does not appropriately capture the reconstruction accuracy for spectra containing both a broadband background and narrow features, as the former dominates the contribution to $R^2$. For a more accurate assessment of the reconstructed absorption spectra, the spectra as measured at various acetylene concentrations are normalized to the measured spectrum at 0 ppm acetylene. The areas under the absorption peaks are then calculated from the normalized absorption spectra (Fig. \ref{fig:fig6}g-i). For the absorption lines analyzed, the integrated areas obtained with the Chebyshev-based reconstruction (Eq.~\ref{eq:least-squares-Cheb}) agree with those measured using the bench-top OSA. In contrast, elastic-$D_1$ regularization broadens the lines and systematically overestimates their areas, illustrating the importance of recovering the line shapes for quantitative absorption spectroscopy.

\subsection{Overcoming multiplex disadvantage in laser spectroscopy}
We demonstrate that the dFT architecture can operate simultaneously as a spectrometer and a reconfigurable notch filter, with the notch positioned at any prescribed wavelength within the operating band using the existing phase shifters and switches. For each switching permutation, the analog phase shifter aligns the transmission minimum with the target wavelength, and the terminal-routing switches adjust how much power is diverted from each MZI arm to its tap port, balancing the amplitudes at the combiner to maximize extinction. In notch-filtering operation, the analog phase shifter and terminal-routing switch settings are optimized and recorded for each switch permutation state during calibration. By rejecting the excitation line before photodetection, the dFT can overcome the longstanding challenge of pump-induced multiplex disadvantage.

\begin{figure}[!ht]
\centering\includegraphics[width=\textwidth]{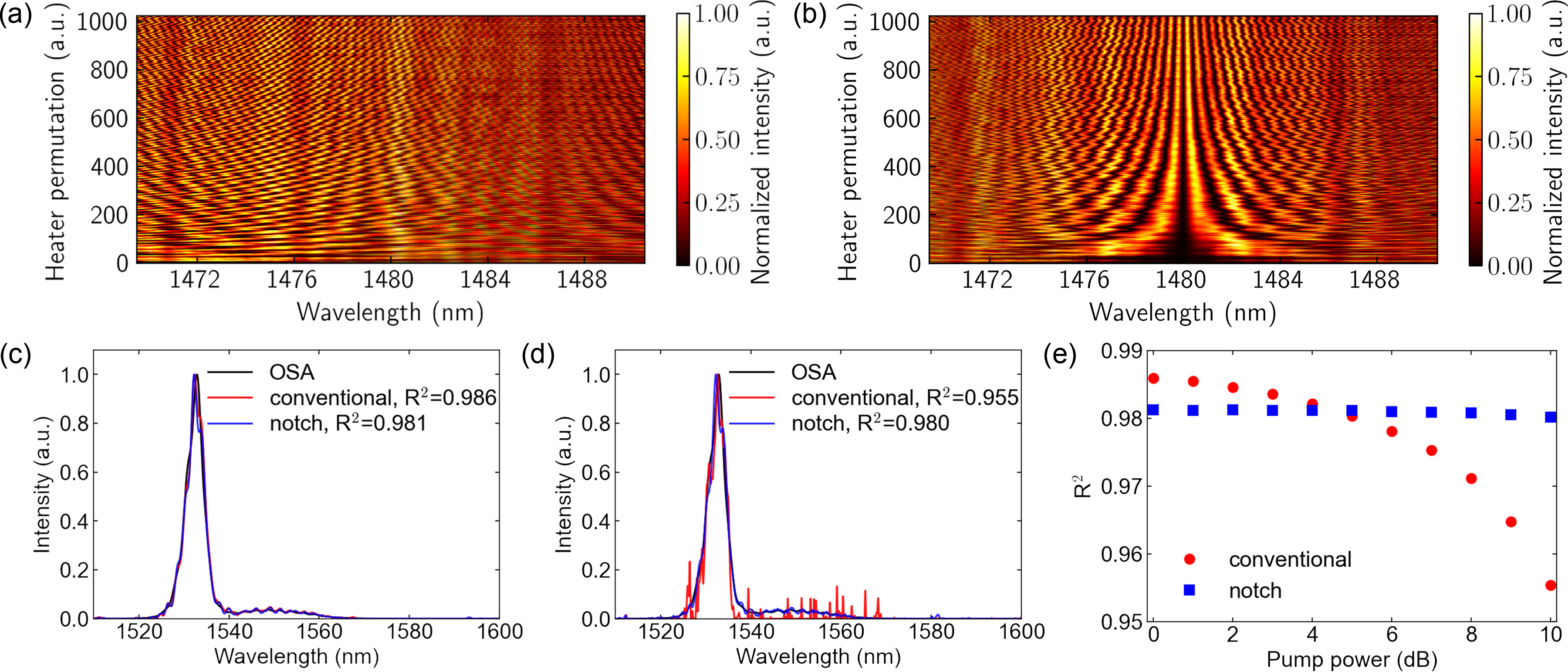}
\caption{(a-b) Color plot of the measured $\mathbf{G}$ around 1480 nm under (a) conventional and (b) notch filtering operation. (c) ASE spectrum from the EDFA alone and (d) ASE spectrum combined with a 1480~nm laser that emulates the pump. Spectra measured with and without notch filtering at 1480~nm are reconstructed using $D_1$ regularization and compared with bench-top OSA measurements. (e) Reconstruction accuracy ($R^2$) as function of pump laser power, where 0~dB corresponds to the pump power at which reconstruction accuracy equals the no-pump measurement in panel (c). \label{fig:fig8}}
\end{figure}

We first verify that tuning the analog phase shifter aligns the transmission minima across all switch permutations. We record two calibration matrices with notch filtering disabled ($\mathbf{G_0}$) and enabled ($\mathbf{G_{notch}}$), sampling all 1024 switch permutations from 1260 to 1640~nm in 0.01~nm steps. In conventional operation, with no additional thermo-optic phase shift applied, the fringe phases appear randomly distributed across the permutations (Fig.~\ref{fig:fig8}a). With notch filtering enabled, the transmission minima for all permutations coincide at the target wavelength, $\lambda_\mathrm{notch}=1480$~nm (Fig.~\ref{fig:fig8}b). The spectral correlation function $C$ (Eq.~\ref{eq:spectral_correlation}) is essentially unchanged between the two settings, consistent with preservation of the spectral resolution (Fig.~\ref{fig:fig2}b and Supplemental Document, Sec.~S4).

We then assess how the notch filtering affects reconstruction in the presence of a strong laser line. We measure the amplified spontaneous emission (ASE) spectrum from an EDFA, both on its own and combined with a 1480~nm laser that emulates the pump. For both inputs, we record interferograms with and without notch filtering, reconstruct the spectra using $D_1$ regularization, and compare them with reference spectra measured using a bench-top OSA. We calculate $R^2$ over 1500--1640~nm (Fig.~\ref{fig:fig8}c--e). Without the pump, both operating modes yield similar reconstruction accuracy (Fig.~\ref{fig:fig8}c). With increasing pump power, the reconstruction accuracy decreases in conventional operation and is maintained with notch filtering over the range shown in Fig.~\ref{fig:fig8}d--e. The average extinction extracted from $\mathbf{G_{notch}}$ is 20.9~dB.

\begin{figure}[!ht]
\centering\includegraphics[width=0.4\textwidth]{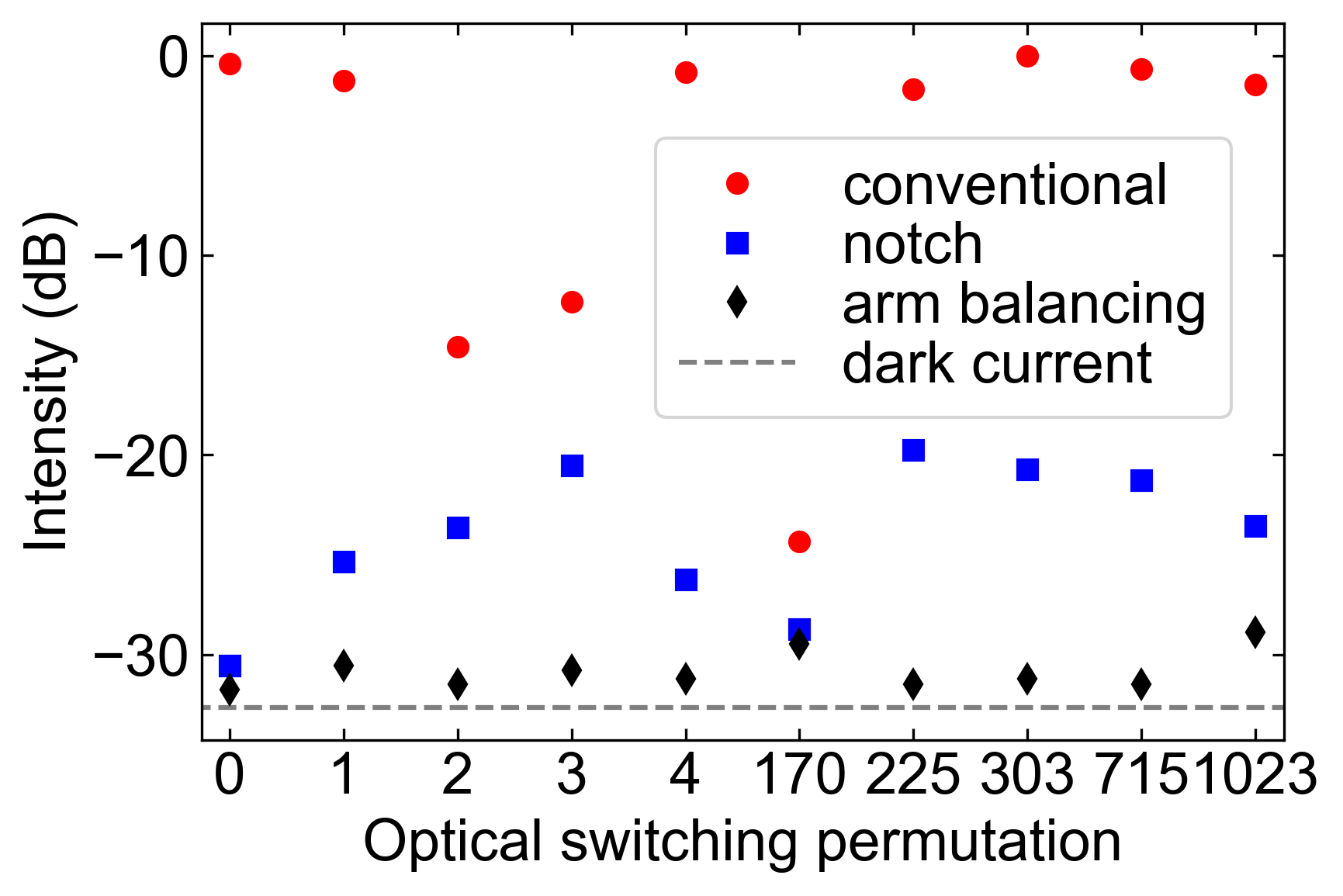}
\caption{Transmittance to Ge PD under conventional operation (red), notch filtering operation with phase alignment only (blue), and notch filtering with arm balancing (black) for various optical switching states. The horizontal dashed line indicates the PD's dark current level. \label{fig:fig9}}
\end{figure}

Next, we show that adjusting the power imbalance with the terminal-selecting switches further increases the extinction ratio. Once the transmission minimum is aligned with the target wavelength, unequal losses in the two MZI arms limit the achievable extinction. These losses can differ due to fabrication imperfections and differences in propagation length. We developed an automated calibration algorithm that uses the measured tap port powers as feedback to adaptively adjust the terminal-routing switches and identify the settings that maximize extinction for each switch permutation. To isolate the effect of arm balancing, we compare the transmission at $\lambda_\mathrm{notch}$ for selected switch permutations under conventional operation, notch filtering with phase alignment only, and notch filtering with arm balancing (Fig.~\ref{fig:fig9}). With arm balancing, the residual signal at the notch wavelength approaches the Ge photodetector dark-current level for all permutations tested, making the measured extinction detector-limited. To estimate the extinction that could be resolved with lower-noise detection, we model differential waveguide loss and switch-setting repeatability for a design compatible with current foundry processes. Our analysis projects an extinction ratio well above 60~dB at 1480~nm (see Supplemental Document, Sec.~S5). This projected extinction is comparable to the best values reported for high-extinction single-stage integrated pump-rejection filters \cite{goswami2022pumprejection,harris2014integratedfiltered} and is enabled by the reconfigurable dFT architecture, which affords feedback-controlled fine-tuning of the arm amplitudes and differential phase to maximize extinction at each switch permutation.

\section{Discussion and Conclusion}
\begin{figure}[!ht]
\centering\includegraphics[width=1\textwidth]{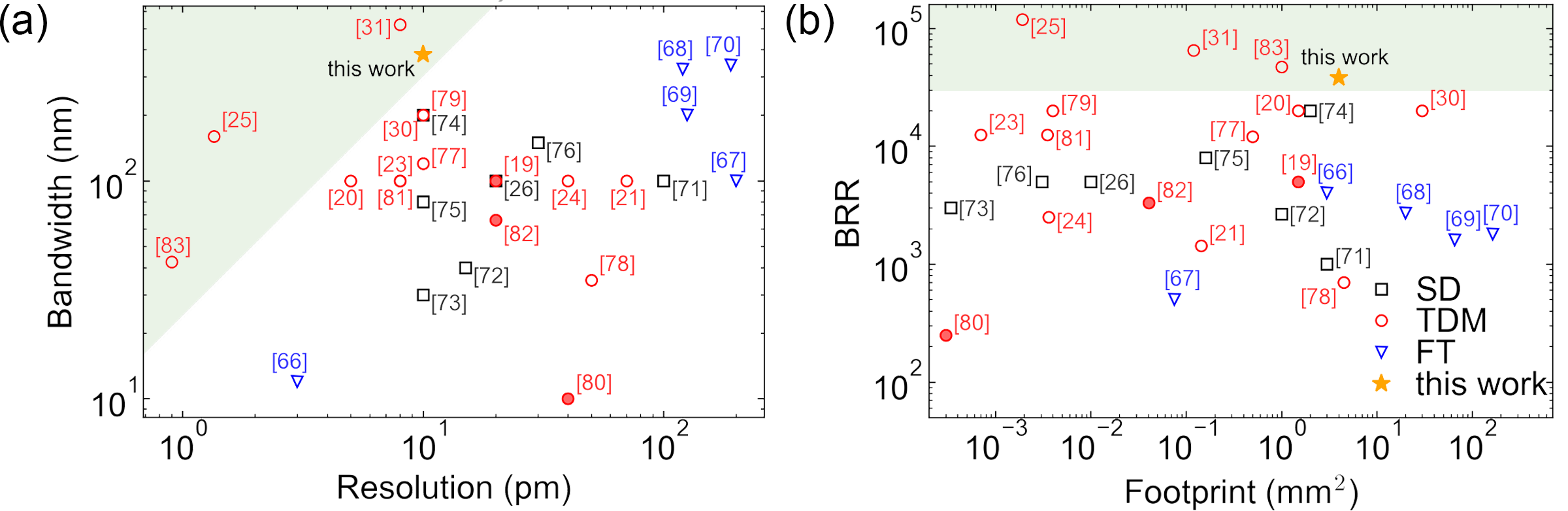}
\caption{(a-b) Plot of (a) bandwidth versus resolution and (b) bandwidth-to-resolution ratio (BRR) for the integrated spectrometers in Table~S1 in the Supplemental Document. The shaded markers indicate on-chip photodetection. The shaded green regions highlight BRR values $\geq$$30000$. \label{fig:fig10}}
\end{figure}

The dFT spectrometer resolves spectral lines separated by 10~pm and operates over a 380~nm span from 1260 to 1640~nm, yielding a bandwidth-to-resolution ratio (BRR) of 38,000. This combination of wavelength coverage and resolution is comparable to that of benchtop near-infrared optical spectrum analyzers \cite{yokogawaAQ6380} and compares favorably with prior integrated Fourier-transform spectrometers and other reconstructive spectrometers with on-chip detection (Fig.~\ref{fig:fig10} and Supplemental Document, Table~S1). The useful span for broadband measurements is presently limited by the declining responsivity of the on-chip Ge photodetector above 1600~nm. Additionally, the high BRR is achieved with a regular set of approximately sinusoidal measurement functions in optical wavenumber, generated by the switch-selected interferometer delays. As shown in our topology study \cite{hu2026grammar}, such Fourier-like responses provide distinct spectral signatures that, combined with the dFT architecture's efficient optical collection, improve reconstruction conditioning and signal-to-noise ratio.

The fully packaged instrument integrates Ge photodetection, temperature calibration and stabilization, custom drive and readout electronics, and a software user interface that automates calibration and spectral acquisition. The reported chip footprint of 4~mm$^2$ includes the photodetector, electrical routing, and wire-bond pads. The optical circuit alone occupies just more than 1~mm$^2$, in part due to the large waveguide bend radii. More compact electrical routing and low-loss multimode bends could further reduce the footprint \cite{jiang2018low,liao2024broadband}.

Two reconstruction methods extend the range of spectra that can be measured with this instrument. For the sparse and continuous broadband spectra tested, retaining only the first-difference penalty ($D_1$) gives nearly the same reconstruction accuracy as elastic-$D_1$. Reducing the number of regularization coefficients from three to one substantially reduces the hyperparameter search space and the associated computational load. For spectra containing many narrow lines on a broad background, we represent the smooth component in a compact Chebyshev polynomial basis and recover the narrow features with a sparsity penalty. This representation reduces the size of the inverse problem compared with fitting two full-length spectral vectors \cite{li2021chip,yao2023integrated}. The narrow-line component can be recovered without prior knowledge of the analyte or a precalibrated spectral library of the kind used in Ref.~\cite{deng2026miniaturized}. For the acetylene lines tested, the integrated absorption areas agree with the benchtop measurements (Fig.~\ref{fig:fig6}).

The dFT architecture can also overcome the multiplex disadvantage, a longstanding barrier to the use of reconstruction-based spectrometers, including FT spectrometers, in laser spectroscopy and other measurements where a bright spectral component can obscure weaker signals \cite{voigtman1987multiplex}. In the experiment emulating laser pumping, notch filtering preserved the reconstruction accuracy of the ASE spectrum as the 1480~nm laser power increased over the range tested. Feedback-guided arm balancing further reduced the residual signal to near the detector dark-current level for the tested switch permutations, and the design analysis projects extinction well above 60~dB with sufficiently repeatable phase control (Supplemental Document, Sec.~S5). The combination of benchtop-class spectral coverage and resolution, automated operation, and programmable optical rejection extends the use of integrated reconstruction-based spectrometers to quantitative measurements of weak spectral features in the presence of intense laser lines.

\section*{Funding}
The authors acknowledge funding support provided by NASA STTR contract 80NSSC23CA018. R.P. was supported in part by the National Institutes of Health (Award No. R21EB036343).

\section*{Acknowledgment}
The authors acknowledge AIM Photonics for photonic chip manufacturing, Silitronics Solutions Inc. for device packaging, and Bridgewater State University for the access to their photonic integrated circuit testing facilities. 

\section*{Disclosures}
The spectrometer design has been patented (U.S. Patent Nos.~10,983,003 and 11,885,677) and licensed to Lightfinder. Diana Mojahed holds an equity interest in Lightfinder.

\section*{Data availability} 
Data underlying the results presented in this paper may be obtained from the authors upon reasonable request.

\section*{Supplemental document}
%See Supplemental Document for supporting content.
See Supplemental Sections below References for supporting content.

\providecommand{\JournalTitle}[1]{#1}

% \bibliographystyle{unsrt}  
% \bibliography{biblio}% common bib file
\setcounter{section}{0}
\setcounter{figure}{0}
\renewcommand{\thefigure}{S\arabic{figure}}
\renewcommand{\thetable}{S\arabic{table}}
\renewcommand{\thesection}{S\arabic{section}}
\section{Broadband adiabatic coupler} \label{sec:suppl:S1}
A 2$\times$2 optical switch enables the optical path length modulation in the dFT spectrometer. A balanced Mach-Zehnder interferometer (MZI) with two broadband $2\times2$ splitter/combiners and two thermo-optic (TO) phase shifters constitutes the optical switch. While directional couplers and multimode interferometers are generally wavelength sensitive, adiabatic mode evolution provides broadband optical splitting \cite{wang2018polarization}. We design a custom broadband adiabatic splitter/combiner that operates over the entire operation bandwidth of the dFT spectrometer (1260-1640 nm). 

The adiabatic coupler \cite{wang2018polarization} consists of three main regions. In the first region, two single mode waveguides of equal width ($w_0$) are tapered to two different widths ($w_1$ and $w_2$). Simultaneously, the wider waveguide is bent and brought into close proximity of the narrower waveguide (similar to a traditional directional coupler). The middle section constitutes the coupling region in which the waveguides are adiabatically tapered back to equal width. The final section the separates the two waveguides into individual output channels by bending them.  

Injecting light from the wider input waveguide excites the fundamental mode in the coupling region, which is predominantly located in the wider waveguide, while light injection from the narrower waveguide results in excitation of the first-order mode, that overlaps predominantly with the narrow waveguide. After tapering back to equal width, both modes generate 3 dB power splitting. However, the fundamental mode splits symmetrically between the two output waveguides (i.e., with zero phase difference between the electric fields), while the first-order mode splits anti-symmetrically (or with $\pi$ phase difference). Book-ending two TO phase shifters with such a mode-evolution based splitter/combiner thus enables broadband optical routing.

\begin{figure*}[htb]
\centering
\includegraphics[width = \textwidth]{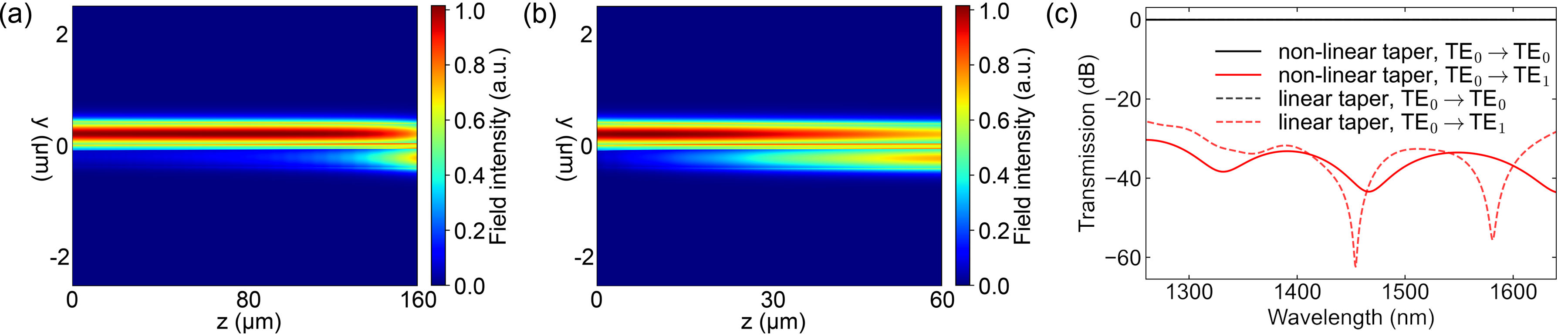}
\caption{(a-b) Cross-sectional view of the field intensity distribution based on eigenmode expansion (EME) for (a) linear 160 \textmu m long taper and (b) non-linear 60 \textmu m long non-linear taper. The narrowest and widest waveguide widths in the tapered region are 280 nm and 400 nm, respectively. (c) Fundamental transverse electric ($TE_0$) mode transmittance through the tapered region into the fundamental mode (black) and first-order mode (TE$_1$, red) for both the linear (solid) and non-linear (dashed) tapering.}\label{fig:suppl:fig1}
\end{figure*}

To minimize the footprint of the coupling region, the waveguides are tapered non-linearly. The taper shape is adjusted based on mode simulation in order to facilitate a constant rate of optical power transfer between the two waveguides. Where the optical power in each of the waveguide in the as a function of the width difference is extracted from finite-difference eigenmode (FDE) simulations. Non-linear tapering reduces the taper length from 160 \textmu m to 60 \textmu m (Fig.~\ref{fig:suppl:fig1}).

\begin{figure*}[htb]
\centering
\includegraphics[width = 0.666\textwidth]{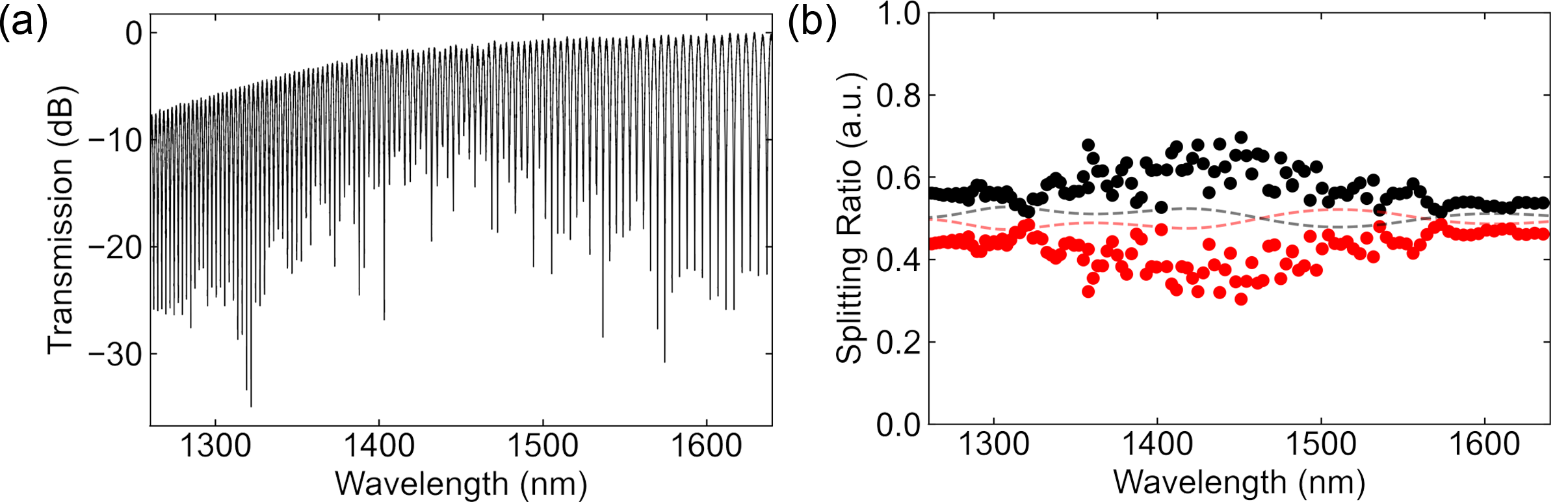}
\caption{(a) Transmission through unbalanced MZI as function of wavelength. (b) Experimental and simulated splitting ratio as extracted from MZI extinction ratio.}\label{fig:suppl:fig2}
\end{figure*}

We extract experimental splitting ratios from the extinction ratio in an unbalanced MZI (Fig.~\ref{fig:suppl:fig2}) \cite{wang2018polarization}. The experimental results indicate that power splitting is further from 3 dB splitting than expected from simulations. The difference is attributed to fabrication imperfections and the fact that simulation considers transverse electric (TE) input only. The measured result however cannot be guaranteed to contain only TE contribution, despite the use of fiber polarization controllers as a result of wavelength dependence of the polarization controller and the polarization state itself. The experimental result thus resemble a worst-case scenario. Finally, perfect power splitting is not required for the dFT spectrometer to operate, as long as each optical switch permutation produces a significantly distinct optical signal at the photodetector.

\section{Asymmetric directional polarization filters}
\begin{figure*}[htb]
\centering
\includegraphics[width = \textwidth]{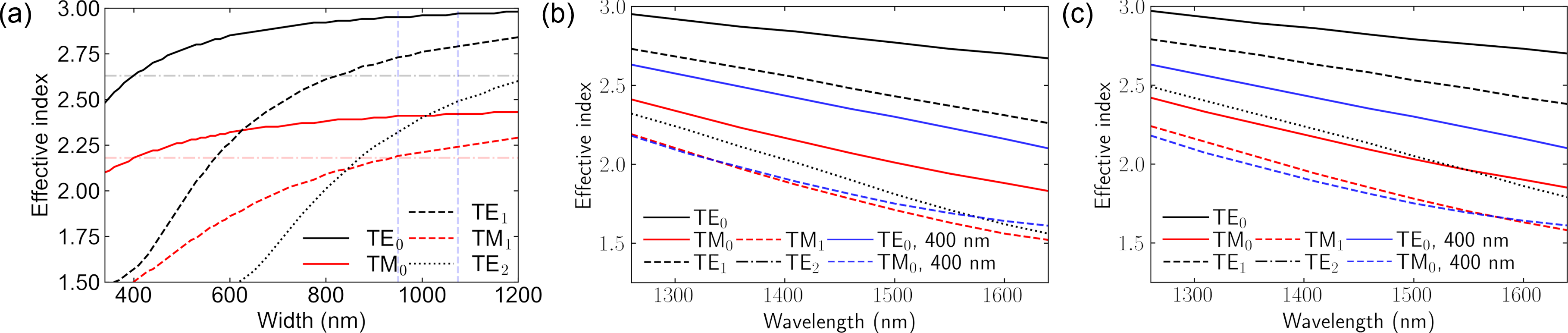}
\caption{(a) Effective index as function of waveguide width at a wavelength of 1260 nm. The horizontal dash-dotted black and red lines indicate $n_\mathrm{eff}$ at $w=400$ nm for TE$_0$ and TM$_0$, respectively. The vertical lines indicate the chosen values for wider waveguide in the asymmetric directional coupler. (b-c) Effective index as function of wavelength for waveguide widths of (c) 950 nm and (d) 1075 nm as well as at w=400 nm (in blue).}\label{fig:suppl:fig3}
\end{figure*}

We design an asymmetric directional coupler based broadband polarization filter \cite{zhang2017compact, xu2017chip}, where a TE-pass filter is created by matching the fundamental transverse magnetic (TM) effective refractive index in the narrow (single mode) waveguide to the first-order TM index in the wider waveguide. Due to the wavelength dependence of the effective refractive index, achieving appropriate index matching over the entire bandwidth is non-trivial (Fig.~\ref{fig:suppl:fig3}). Instead of a single combination of waveguide geometries, we design two separate asymmetric directional couplers. The main (narrow) waveguide width is set to 400 nm throughout the device, the wider waveguide widths are 950 nm and 1075 nm, and the coupling gap is fixed at 200 nm. Optimal coupler lengths are extracted from finite-difference time-domain (FDTD) simulations as 10 \textmu m and 5 \textmu m, respectively. 

\begin{figure*}[htb]
\centering
\includegraphics[width = 0.333\textwidth]{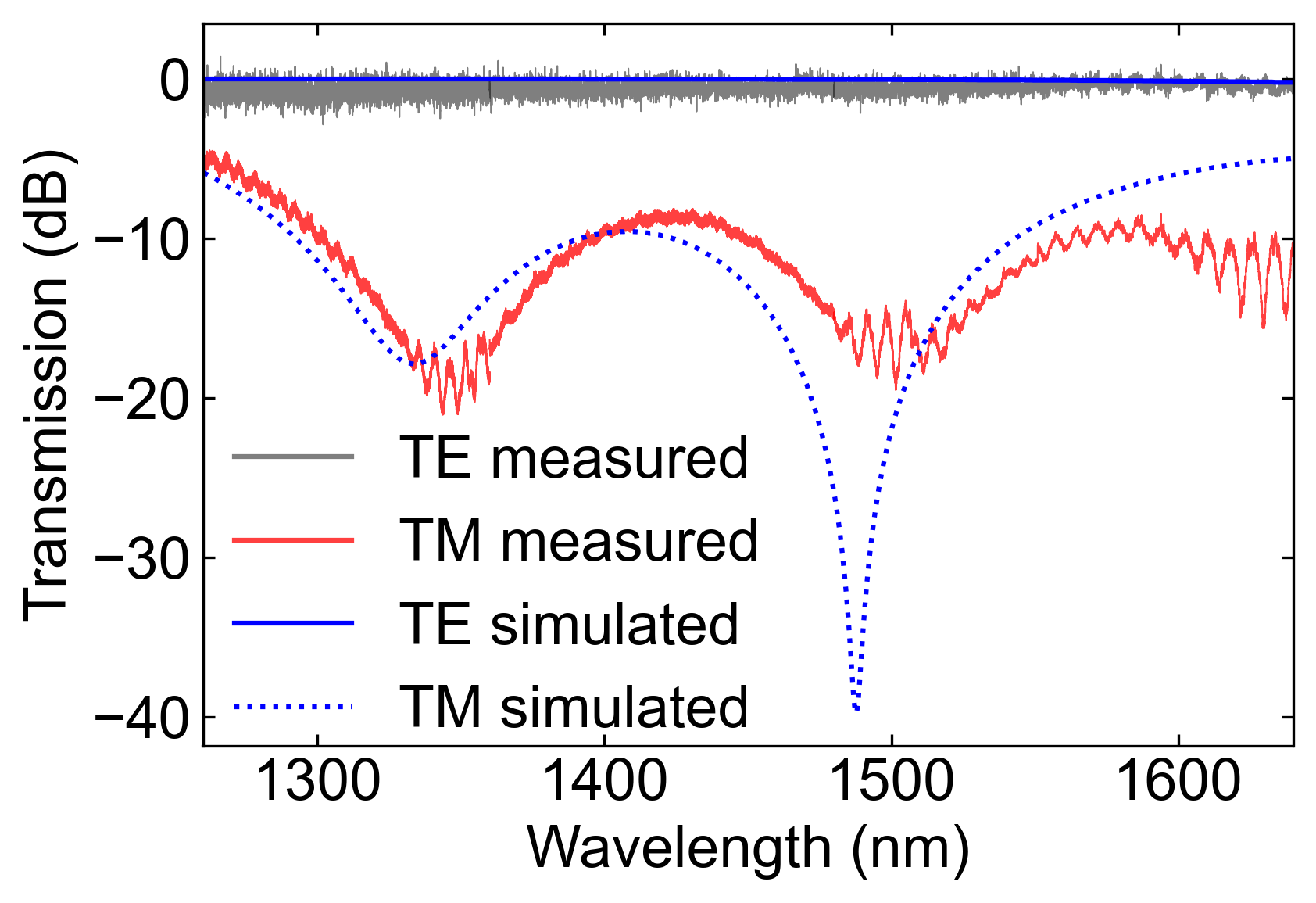}
\caption{Experimental and simulated transmission through the two asymmetric directional couplers as function of wavelength.}\label{fig:suppl:fig4}
\end{figure*}

A single pass through the two asymmetric directional couplers achieves $>$5 dB extinction of the TM mode over the entire wavelength range of interest (Fig.~\ref{fig:suppl:fig4}) with minimal TE insertion loss ($<$0.21 dB). Cascading eight asymmetric directional couplers, i.e. four with 950 nm and four with 1075 nm, thus enables $\geq$20 dB TM extinction over the entire spectrometer bandwidth with $<$0.84 dB TE insertion loss. 

\section{Thermo-optic phase shifter calibration}
\begin{figure*}[htb]
\centering
\includegraphics[width = 0.666\textwidth]{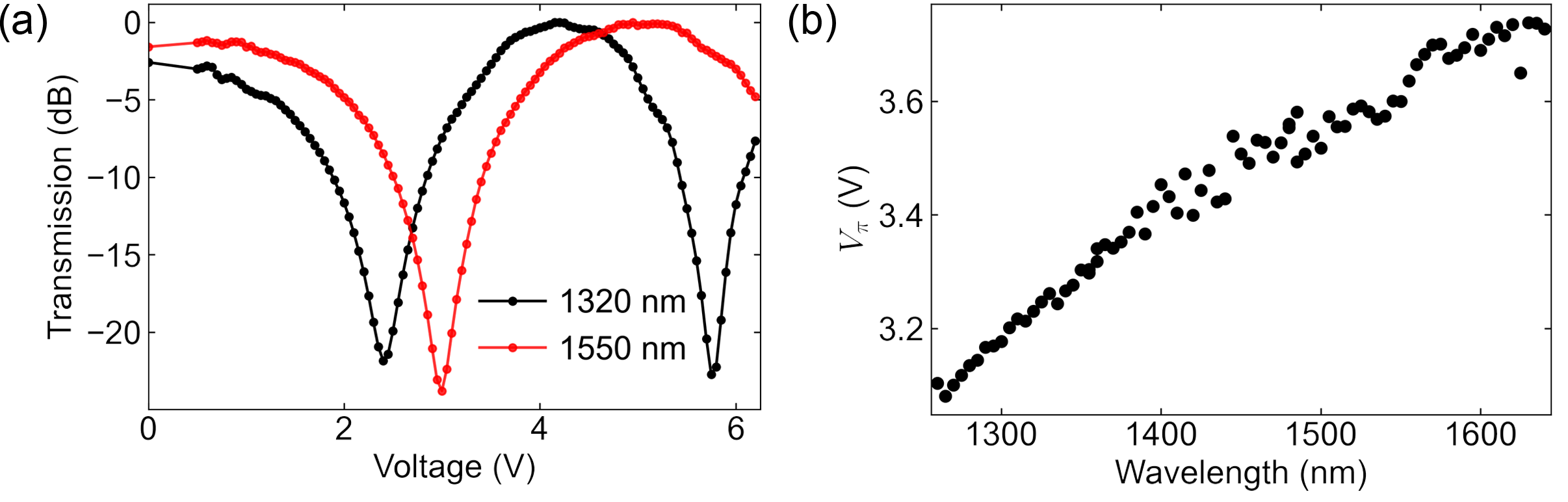}
\caption{(a) Measured through transmission through an optical switch as function of applied voltage. (b) Extracted voltage required for $\pi$ phase shift as function of wavelength.}\label{fig:suppl:fig5}
\end{figure*}

We calibrate the TO phase shifter by measuring the through transmission through an optical switch as function of applied voltage to one of the TO phase shifters at various wavelengths (Fig.~\ref{fig:suppl:fig5}). From the transmission data, the $\pi$ phase shifting voltage ($V_\pi$) is determined as function of wavelength. We note that the wavelength dependence of the TO phase shifter does not hinder dFT spectrometer operation, as long as each optical switch permutation produces a significantly distinct optical signal at the photodetector.

\section{Spectral correlation under notch filtering operation}
\begin{figure*}[htb]
\centering
\includegraphics[width = 0.666\textwidth]{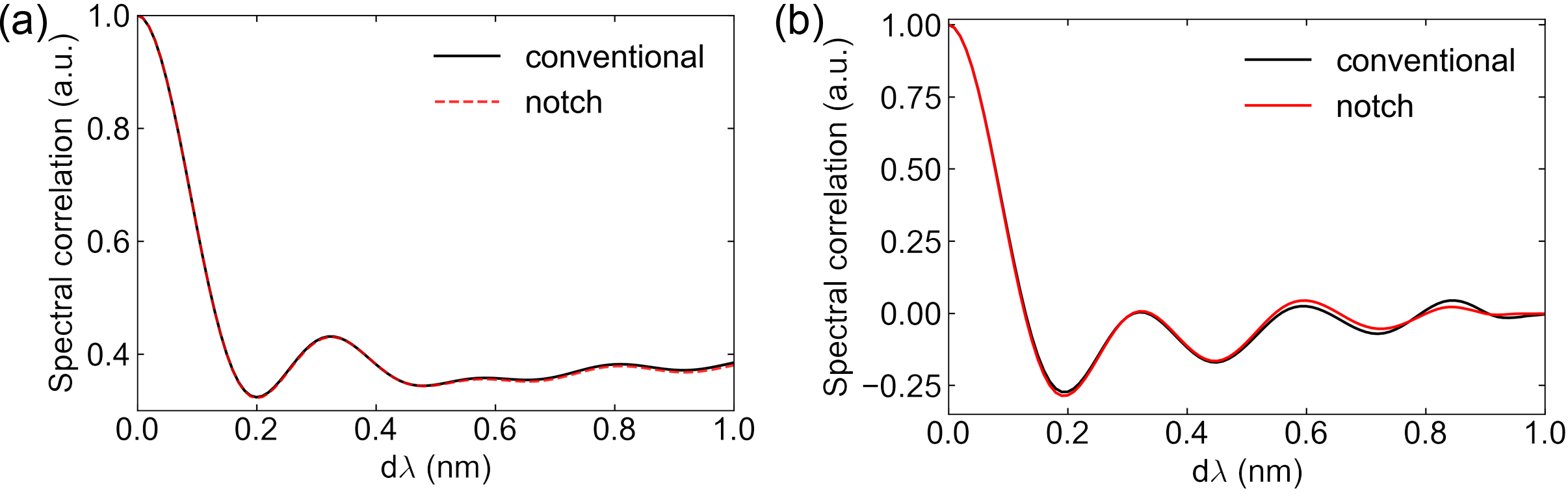}
\caption{(a-b) Spectral correlation for conventional and notch filtering operation (a) evaluated over full calibration matrix and (b) evaluated around 1480 nm only.}\label{fig:suppl:fig6}
\end{figure*}

We compare the spectral correlation (Eq.~2 in the main text) of the spectrometer in notch filtering mode with the resolution of the conventional dFT spectrometer, the spectral correlation functions are calculated (Fig.~\ref{fig:suppl:fig6}). Since the largest difference between $\mathbf{G}_\mathrm{conv}$ and $\mathbf{G}_\mathrm{notch}$ is observed around $\lambda_\mathrm{notch}$, we also calculate the spectral correlation for 1 nm wavelength range around 1480 nm. In line with earlier results (Fig.~2b in the main text), the spectral correlation functions for $\mathbf{G_\mathrm{conv}}$ and $\mathbf{G_\mathrm{notch}}$ are nearly identical, indicating that the spectrometer resolution is not impacted by the notch filtering.

\section{Projected notch-filter extinction with arm balancing}\label{sec:suppl:S5}

We estimate the pump extinction achievable in a digital Fourier-transform (dFT)
spectrometer designed to minimize arm-power imbalance at the target wavelength
$\lambda_{\mathrm{p}}=1480\,\mathrm{nm}$. The input splitter and output
combiner are assumed to be balanced at zero delay, such that differential
waveguide propagation loss sets the initial imbalance at nonzero delays.
For each switching permutation, the arm-balancing output switch attenuates
the stronger arm, and the dFT phase is retuned to the pump fringe minimum.

\paragraph{Initial arm-power ratio.}
Let $R=P_{\mathrm{low}}/P_{\mathrm{high}}$ be the effective power ratio of
the two arm contributions at the monitored output before trimming. The
1024 permutations span a maximum physical arm-length difference of
$\Delta L_{\max}=(1024-1)(1.5\,\mu\mathrm{m})=1.5345\,\mathrm{mm}$.
For propagation loss $\alpha$ in dB/cm and $\Delta L$ in centimeters,
\mbox{$R(\Delta L)=10^{-\alpha|\Delta L|/10}$}. We adopt
$\alpha=0.30\,\mathrm{dB/cm}$ as a design value, based on the reported
loss of a silicon waveguide measured at
1550~nm~\cite{hashemi2026}. Applying this value at 1480~nm yields a
worst-state differential loss of $0.0460\,\mathrm{dB}$ and $R=0.9895$.
The estimate assumes that state-dependent excess loss in the switches
and bends is small compared with this differential propagation loss.

\paragraph{Sensitivity of the balancing switch.}
We model the selected output of the ideal lossless $2\times2$ balancing
switch by the field transmission $t(\varphi)=(1+e^{i\varphi})/2$,
where $\varphi$ is the phase difference within the switch. Its power
transmittance is $T(\varphi)=(1+\cos\varphi)/2$.
Normalizing the stronger arm power to unity, the nominal trim is
$T(\varphi_0)=R$, with $\varphi_0=\arccos(2R-1)$. For a small
phase deviation $\Delta\varphi$ when the switch is returned to this bias,
\begin{equation}
T'=T(\varphi_0+\Delta\varphi)
=R-\sqrt{R(1-R)}\,\Delta\varphi
+\mathcal{O}\!\left((\Delta\varphi)^2\right).
\label{eq:linearization}
\end{equation}

\paragraph{Extinction after phase relocking.}
When the dFT phase is retuned, the two contributions reach antiphase at
the pump wavelength. The ratio of the minimum power to the constructive
fringe maximum for the same permutation is
\begin{align}
\frac{P_{\min}}{P_{\max}}
&=\left(\frac{\sqrt{T'}-\sqrt{R}}{\sqrt{T'}+\sqrt{R}}\right)^2
\label{eq:exact}\\
&\simeq \frac{1}{16}\left(\frac{1}{R}-1\right)(\Delta\varphi)^2.
\label{eq:approx}
\end{align}
The last line follows by expanding $\sqrt{T'}$ about $\sqrt{R}$ and
using Eq.~\eqref{eq:linearization}. For $R=0.9895$ and an assumed
internal switch phase deviation of magnitude $0.005\pi$
(15.7~mrad), Eq.~\eqref{eq:approx} gives
\begin{equation}
\mathrm{ER}_{\mathrm{dB}}
=-10\log_{10}\!\left[
\frac{1}{16}\left(\frac{1}{0.9895}-1\right)(0.005\pi)^2
\right]
\simeq 67.9~\mathrm{dB}.
\label{eq:er}
\end{equation}
Using the exact transmittance in Eq.~\eqref{eq:exact} gives
67.5 and 68.2~dB for positive and negative switch phase deviations,
respectively.

\clearpage
\section{Comparison with integrated near-infrared spectrometers}

\begin{table}[!htb]
    \centering
    \caption{Spectrometer type, architecture, resolution ($\delta\lambda$), bandwidth ($\Delta\lambda$), footprint ($F$), $M$, and the number of detectors ($D$) for state-of-the-art photonic integrated spatially dispersed (SD) or time-domain modulated (TDM) computational spectrometers and FT spectrometers operating in the near-infrared.}
    \resizebox{\textwidth}{!}{%
    \begin{tabular}{cccccccc}
        \hline
        Ref. & Type &  Architecture & $\delta\lambda$ (pm) & $\Delta\lambda$ (nm) & $F$ (mm$^{2}$) & M & D \\
        \hline
        \cite{yi2022high} & TDM & two stage speckle  & 20 & 100 & 1.5 & 384 & 6 \\
        \cite{xu2023cavity} & TDM & cavity-enhanced speckle & 5 & 100 & 1.5 & 2001 & 1 \\
        \cite{zhang2025scalable} & TDM & in-plane metasurface & 70 & 100 & 0.14 & 1200 & N/A$^a$ \\
        \cite{xu2023integrated} & TDM & multimode MRR & 8 & 100 & 0.0007 & 1250 & 2 \\
        \cite{xu2023breaking} & TDM & photonic molecule & 40 & 100 & 0.0036 & 2501 & 1 \\
        \cite{deng2026miniaturized} & TDM & MRR vernier caliper & 1.35 & 160 & 0.0019 & 2100$^b$ & 1 \\
        \cite{chen2026miniaturized} & SD & microdisk resonator &  20 & 100 & 0.01 & 24 & 24 \\
        \cite{yao2023integrated} & TDM & cascaded MZIs & 10 & 200 & 30 & 729 & 1 \\
        \cite{yao2024chip_metrology} & TDM & cascaded MRRs & 8 & 520 & 0.12 & 4096 & 1 \\

        %\cite{zheng2019microring} & FT & MRR assisted FT &  470 & 90 & 0.22 &  &  1 \\
        \cite{paudel2020ultra} & FT & speckle-enhanced FT & 3 & 12 & 3 & 640 & N/A$^a$  \\
        %\cite{gonzalez2021broadband} & FT & stationary FT & 49 & 200 & 2 & 288 & 16 \\
        %\cite{li2021integrated} & FT & parallel TO FT & 160 & 130 &  & & 3 \\
        \cite{chen2024high} & FT & MEMS FT &  200 & 100 & 0.075 & 53 & 1 \\
        \cite{finco2024monolithic} & FT & stationary-wave integrated FT & 120 & 325 & 20 & & N/A$^a$\\
        \cite{xu2024scalable} & FT & 2D FT & 125 & 200 & 66 & & 128 \\
        \cite{liang2025ultra} & FT &  EO FT & 190 & 340 & 164 & & 1  \\
        %\cite{hadibrata2021compact} & SD & disordered modes & 250 & 30 & 0.0004 & 8 & 8 \\
        \cite{li2023integrated} & SD & self-coupled waveguides & 100 & 100 & 3 & 64 & 64 \\
        % \cite{li2023inverse} & SD & coherent network & 100 & 20 & 0.026 & 5 & 5 \\
        \cite{lin2023high} & SD & disordered MRR lattice & 15 & 40 & 1 & 4096 & N/A$^a$\\
        \cite{choi2025inversely} & SD & multimode interference &  10 & 30 & 0.0003 & 12 & 12 \\
        \cite{tian2026single} & SD & passive network & 10 & 200 & 2 & 2730 & N/A$^a$ \\
        \cite{zhang2025chip} & SD & coupled multimode waveguides & 10 & 80 & 0.16 & 36 & 12 \\

        \cite{xue2026broadband} & SD & cavity-enhanced speckle & 30 & 150 & 0.0031 & 64 & 8 \\

        \cite{li2024inversely} & TDM & MZI network & 10 & 120 & 0.5 & 400 & 1 \\
       % \cite{pavanello2019broadband} & \\ NOT NIR
        \cite{xu2024integrated} & TDM & MZIs + diffractive network & 50 & 35 & 4.5 & 160 & 16  \\
        \cite{zhang2024chip} & TDM & cascaded MRRs & 10 & 200 & 0.004 & 2187 & 3 \\
        \cite{zhao2024miniaturized} & TDM & TPA$^c$ \ in MRR &  40 & 10 & 0.0003 & & 1\\
        \cite{zhang2025miniaturized} & TDM & disordered photonic molecule & 8 & 100 & 0.0035 & 300 & 1\\
        \cite{zhang2025monolithically} & TDM & high-Q MRR & 20 & 66 & 0.041 & 1001 & 1 \\
        \cite{he2026hyper} & TDM & recursive inverse design & 0.9 & 42.5$^d$ & 1 & 1024 & 1 \\
        This work & FT  & dFT & 10 & 380 & 4 & 4096 & 1 \\
        \hline
    \end{tabular}
    }
    \par\smallskip
    \label{tab:suppl:comparison}
$^a$Off-chip camera instead of PD(s).\\
$^b$Estimate based on physical resolution and bandwidth.\\
$^c$Two photon absorption (TPA).\\
$^d$Considering experimental results for C-band channel only.
\end{table}

\end{document}